\pdfoutput=1
\documentclass[sigconf, nonacm]{acmart}

\usepackage{textcase}
\makeatletter
\expandafter\def\expandafter\@secfont\expandafter{\@secfont\MakeTextUppercase}
\makeatother

\usepackage{amsmath}
\usepackage{booktabs}
\usepackage{multirow}
\usepackage{makecell}
\usepackage[inline]{enumitem}
\usepackage{graphicx}
\usepackage{xcolor}
\usepackage{algorithm}
\usepackage{algpseudocode}

\graphicspath{{figures/}}
\usepackage{xspace}
\providecommand{\MethodName}[1]{#1}
\providecommand{\DatasetName}[1]{#1}
\providecommand{\ModelName}[1]{#1}

\newcommand{\methMiqro}{\MethodName{Miqro}\xspace}
\newcommand{\methCSV}{\MethodName{CSV}\xspace}
\newcommand{\methBARGAIN}{\MethodName{BARGAIN}\xspace}
\newcommand{\methScaleDoc}{\MethodName{ScaleDoc}\xspace}
\newcommand{\methJEVDB}{\MethodName{JEVDB}\xspace}
\newcommand{\methLOTUS}{\MethodName{LOTUS}\xspace}

\newcommand{\dsPubMed}{\DatasetName{PubMed}\xspace}
\newcommand{\dsGovReport}{\DatasetName{GovReport}\xspace}
\newcommand{\dsBigPatent}{\DatasetName{BigPatent}\xspace}
\newcommand{\dsTwitter}{\DatasetName{Twitter}\xspace}
\newcommand{\dsToxic}{\DatasetName{Toxic}\xspace}
\newcommand{\dsIMDB}{\DatasetName{IMDB}\xspace}

\newcommand{\oracleLLM}{\ModelName{Llama-3.1-70B-Instruct}\xspace}
\newcommand{\proxyLLM}{\ModelName{Llama-3.1-8B-Instruct}\xspace}
\newcommand{\gemmaLLM}{\ModelName{Gemma-4-31B-it}\xspace}
\newcommand{\bigLLM}{\ModelName{Llama-3.1-405B-Instruct-FP8}\xspace}

\newcommand{\Lset}{\mathcal{L}}
\newcommand{\Gset}{\mathcal{G}}
\newcommand{\Rset}{\mathcal{R}}
\newcommand{\Aset}{\mathcal{A}}
\newcommand{\Uset}{\mathcal{L}_0}
\newcommand{\Tset}{T_s}
\newcommand{\tcall}{t_{\mathrm{oracle}}}
\newcommand{\Tstop}{\overline{C}}
\newcommand{\Tnext}{\widehat{C}}
\newcommand{\mJ}{m_{\mathrm{jev}}}
\newcommand{\mP}{m_{\mathrm{pq}}}
\newcommand{\price}{\mathrm{price}}

\begin{document}
\title{Miqro: Mid-Query Re-Optimization of LLM Semantic Filters over Shared Oracle Labels}

\settopmatter{authorsperrow=4}

\author{Kyoungmin Kim}
\affiliation{%
  \institution{KAIST}
  \city{Daejeon}
  \country{Republic of Korea}
}
\email{kmkim@ldis.kaist.ac.kr}

\author{Eunjae Jung}
\authornote{These authors contributed equally to this work.}
\affiliation{%
  \institution{KAIST}
  \city{Daejeon}
  \country{Republic of Korea}
}
\email{tolove2011@kaist.ac.kr}

\author{Martin Catheland}
\authornotemark[1]
\affiliation{%
  \institution{EPFL}
  \city{Lausanne}
  \country{Switzerland}
}
\email{m.catheland@gmail.com}

\author{Elif Balcioglu}
\authornotemark[1]
\affiliation{%
  \institution{Oracle}
  \city{Zurich}
  \country{Switzerland}
}
\email{elifsemabalcioglu@gmail.com}

\author{Zhengle Wang}
\affiliation{%
  \institution{Purdue University}
  \city{West Lafayette}
  \country{USA}
}
\email{wang7690@purdue.edu}

\author{Chunwei Liu}
\affiliation{%
  \institution{Purdue University}
  \city{West Lafayette}
  \country{USA}
}
\email{chunwei@purdue.edu}

\author{Anastasia Ailamaki}
\affiliation{%
  \institution{EPFL}
  \city{Lausanne}
  \country{Switzerland}
}
\email{anastasia.ailamaki@epfl.ch}

\begin{abstract}
A semantic filter returns the documents of a corpus that satisfy a
natural-language predicate. Calling a large language model (LLM) on
every document gives the answer the user wants but is costly. Existing methods therefore answer most documents with a \emph{proxy},
a cheaper component that answers in the LLM's place --- a vote over
document clusters, a pre-built relevance model, or a model trained for
the query --- and call the LLM only on the rest, subject to an
accuracy target. Each method fixes one kind of proxy before the run and labels its
own sample of documents with the LLM for that proxy. We present
\methMiqro, a semantic filter that combines the three kinds of proxy in
one plan and rests on two rules. First, a label is bought from the LLM
once and serves every proxy that may answer the labeled document,
and a score computed for one proxy becomes an input of the next.
Second, a step, such as buying more labels or running another proxy, is
taken only if its predicted end-to-end cost is lower than the known cost
of stopping now. When the plan stops, the cluster proxy answers
only the set of clusters that leaves the fewest documents for the LLM. On six corpora of $10$K to
$100$K documents at a $90\%$ accuracy target, \methMiqro is
$1.4$--$2.4\times$ faster end to end than the best baseline on each
corpus and faster than the fastest baseline on $14$ to $16$ of the
$20$ queries of each corpus. It meets the target on $118$ of $120$
queries, against $117$ to $120$ for the baselines, one of which has a
statistical guarantee ($117$).
\end{abstract}

\maketitle
\section{Introduction}\label{sec:intro}

Database engines are increasingly asked to evaluate predicates that are
not expressible in SQL~\cite{liu2024palimpzest,patel2024lotus}. A
clinician may want every medical abstract that ``describes a randomized
trial of an oncology drug''; an analyst may want every post that
``expresses hate toward a group''. Such a \emph{semantic filter} has no
closed schema and no cheap implementation. The only general way to
evaluate it is to call a large language model (LLM) on every
document~\cite{wang2023zero,scaledoc}. We call this LLM the
\emph{oracle}, and its answers \emph{labels}. Labeling the $10$K abstracts
of \dsPubMed with \oracleLLM takes about $1{,}300$ seconds for a
single predicate, and the $100$K reviews of \dsIMDB about $10{,}000$.

To cut this cost, recent work treats the oracle as an expensive user-defined
function and applies it to as few documents as possible, subject to a
user-specified accuracy target $\alpha$ (e.g., $0.9$). The other
documents are answered by a \emph{proxy}, a component cheaper than
the oracle that answers documents in its place. We use the term in the
broad sense of \methBARGAIN~\cite{bargain2025} and
\methLOTUS~\cite{patel2024lotus}. The existing methods use three
kinds of proxy.
(1)~A \emph{cluster proxy} groups documents with similar text into
clusters and answers a cluster by the majority label of a few labeled
members, as in \methCSV~\cite{csv2026}.
(2)~A \emph{pre-built proxy} is a model trained in advance, and it
scores documents for a new predicate without oracle labels. \methBARGAIN
uses a small LLM, and \MethodName{JEVDB-Cascade}~\cite{wang2026jevdb}
(\methJEVDB for short) a \emph{relevance model}, which estimates whether a
document satisfies a predicate.
(3)~A \emph{per-query proxy} is a small model trained for the query on
oracle labels, as in \methScaleDoc~\cite{scaledoc}.
A proxy with a score answers the documents whose score is clearly low or
clearly high, and sends the documents in between, its \emph{band}, to
the oracle. A smaller band therefore means fewer oracle calls.
Each method labels its own sample of documents with the
oracle to decide which documents its proxy answers.

\begin{figure}[t]
\centering
\includegraphics[width=\linewidth]{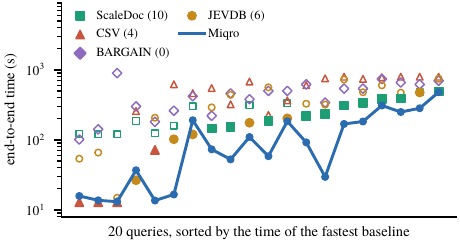}
\vspace*{-0.5cm}
\caption{End-to-end time per query on \dsTwitter at accuracy target
$0.9$. Filled markers show the fastest baseline
of each query; the number of queries it wins is in parentheses.
\methMiqro is faster than the fastest baseline on $15$ of the $20$
queries.}
\label{fig:intro}
\vspace*{-0.4cm}
\end{figure}

No existing method, however, is fastest on every query.
Figure~\ref{fig:intro} shows the end-to-end time of these four methods,
which we use as baselines, on the $20$ queries of the \dsTwitter
corpus. The fastest method changes from query to query.
\methScaleDoc is fastest on $10$ queries, \methJEVDB on $6$, and
\methCSV on $4$.
The size of a proxy's band depends on how well the proxy's
score separates documents with label $1$ (yes) from
documents with label $0$ (no) for the given predicate, and only oracle labels
show how well. Testing every proxy on one labeled sample before the run,
as Stretto does for semantic operators~\cite{sanmartino2026stretto},
fixes the number of labels in advance. However, too few leave a wide band for
the oracle, and too many pay for labels the chosen proxy does not need.

Even with hindsight, running the fastest of these methods on each
query leaves time to save, because each method has one proxy and applies
it to the whole corpus. \methCSV eventually sends every cluster whose sampled labels
still disagree to the oracle, although a score could answer most of its
documents. \methJEVDB and \methBARGAIN use a score that is computed
without oracle labels, and their band is large on the predicates where
this score and the oracle disagree. \methScaleDoc fits its proxy to the
oracle, but from labels alone, and buys labels for $12\%$ of the corpus
on every query. A plan that holds all three kinds of proxy can cover
each of these limits with another proxy. The cluster proxy answers the
clusters it can and leaves only the other documents to a proxy with a
score. The per-query proxy starts from the pre-built score and buys
labels only while they pay off, which takes fewer labels than
\methScaleDoc on $118$ of our $120$ queries. On our six corpora, such a
plan is $1.3$ to $1.9\times$ faster than the fastest baseline of each
query (\S\ref{sec:exp:e2e}).

\emph{We therefore do not propose a new kind of proxy.} Like a query
optimizer, which finds a faster plan by choosing among existing join
algorithms, we keep the three existing kinds of proxy and decide during the
run whether to run the next proxy, how many labels to buy, when to stop, and
which proxy answers.

Our approach starts from an old idea in relational query
processing. When a relational engine finds halfway through a query that
its plan is poor, it does not start over. It re-optimizes the rest of
the query and reuses the intermediate results it has already
materialized~\cite{kabra1998midquery,markl2004pop}. We carry this
idea over to semantic filters, where the costly intermediate results
are oracle labels. All plans of a relational query return the same result, and a
materialized result is correct in every plan that uses it. The plans of
a semantic filter, in contrast, may return different answers, and each
plan estimates from labels how often a proxy is wrong. A label bought
for one proxy may be used for another proxy only if the
label does not make the estimate too low. Under this condition, a
semantic filter can keep every label it has bought and decide from
these labels what to run next.

We call this principle \emph{buy once, decide many}, and
build \methMiqro on it. \methMiqro
places a cluster, a pre-built, and a per-query proxy in one plan, in increasing order of the time they
add per document. The cluster proxy votes on every cluster first,
and the pre-built and the per-query proxy are alternatives for the
documents the clusters do not answer. Both choose
their band from oracle labels, which we call \emph{calibration}, and the
one whose band holds fewer documents answers the documents outside its band. Unlike the proxy of \methScaleDoc, which compares one vector of the
predicate with one vector of the document, the per-query proxy of
\methMiqro reads the two vectors together in one network and takes the score
of the pre-built proxy as an input (\S\ref{sec:miqro:proxy}).

We use two rules that make this plan fast. Under \emph{Rule~1}, \methMiqro keeps every label it has
bought and every score it has computed as a result that later steps
reuse. The uniform sample bought for the cluster vote also calibrates the
pre-built proxy and trains the per-query proxy, and
the score of the
pre-built proxy becomes an input of the per-query proxy. Under \emph{Rule~2}, after each step,
\methMiqro compares the known cost of stopping now (the time spent so far plus
the oracle calls for the smallest band the proxies leave) with the predicted end-to-end
cost of taking one more step and then stopping, and takes the step only
if the prediction is lower.
\methMiqro also chooses which clusters the cluster proxy
answers.
The wrong answers of a cluster use up part of the error budget, the
number of wrong answers that the accuracy target allows, which the other
proxies could have used on harder documents. \methMiqro therefore lets
the cluster proxy vote first but answer only when the plan stops, and
only for the set of clusters that leaves the smallest band for the
oracle. Answering
right after the vote instead, as \methCSV does, makes \methMiqro $3\%$ to
$9\%$ slower.
The two rules also apply to other proxies as well (\S\ref{sec:plans:cost}).

Each rule answers a question that does not arise in the fixed plans
of existing methods, namely which label may serve which proxy
(\S\ref{sec:plans:rules}) and when one more step is worth its price
(\S\ref{sec:plans:cost}). Answering these two questions leads to the
following contributions.
\begin{enumerate}[topsep=2pt,itemsep=1pt,leftmargin=1.4em]
\item \textbf{Reuse of oracle labels and scores across proxies}
(\S\ref{sec:plans}, \S\ref{sec:miqro:carry}). We write the existing
methods as plans built from six operators inside the filter and one shared state. We then give four conditions for using, in one proxy, a label or a score that was obtained for another proxy (Rule~1).
\item \textbf{Deciding by cost during the run}
(\S\ref{sec:plans:cost}, \S\ref{sec:miqro:proxy}). Under Rule~2, the price of a step
is computed from the documents the step scores and the labels it buys, and
its benefit is predicted from the bands measured so far. \methMiqro buys labels in several
purchases, chooses whether each purchase calibrates or trains the per-query
proxy, and stops when one more purchase is predicted not to pay off.
\item \textbf{\methMiqro} (\S\ref{sec:miqro}). A semantic filter
that applies the two rules to a cluster, a pre-built, and a per-query
proxy. The three proxies share one \emph{error budget}. Because a
cluster answered early can use up this budget at a poor rate, the
cluster proxy votes first but answers last, and only for the set
of clusters that leaves the smallest band.
\item \textbf{Comprehensive evaluation} (\S\ref{sec:exp}). On six corpora of $10$K
to $100$K documents with $20$ queries each, \methMiqro is
$1.4$--$2.4\times$ faster end to end than the best baseline on each
corpus and faster than the fastest baseline on $14$--$16$ of the
$20$ queries of each corpus. It meets the accuracy target on $118$ of
the $120$ queries, against $117$--$120$ for the baselines,
including \methBARGAIN, which comes with a statistical guarantee.
On four corpora, without sharing labels across proxies,
\methMiqro is $17$--$25\%$ slower, and without passing the pre-built
score to the per-query proxy, $10$--$25\%$ slower. Variants that fix
the number of labels before the run are $2$--$32\%$ slower.
\end{enumerate}

\section{Problem and Cost Model}\label{sec:problem}

This section explains what a semantic filter must return and how its cost
is counted.

\emph{Problem.}
A corpus $D=\{d_1,\dots,d_N\}$ of $N=|D|$ documents and a natural-language predicate $q$ are
given. For any document $d_i$, the oracle returns a label
$y_i\in\{0,1\}$ ($1$ means $d_i$ satisfies $q$). A semantic filter outputs an answer $\hat y_i\in\{0,1\}$ for
every document. The goal is an accuracy
$\frac{1}{N}\sum_i \mathbf{1}[\hat y_i=y_i]$ of at least the \emph{accuracy target}
$\alpha$ at the smallest cost. Equivalently, at most $B=(1-\alpha)N$
documents may be answered wrongly; we call $B$ the \emph{error budget}.
Like \methScaleDoc and \methCSV, \methMiqro aims at the accuracy target without
a formal guarantee; \S\ref{sec:exp:acc} measures how often it is
missed. As in prior
work~\cite{scaledoc,csv2026,bargain2025}, the oracle's labels are the
ground truth, since the user has chosen this LLM to define what the
predicate means, and human labeling is extremely costly.

\emph{Cost model.}
The cost of a method is its end-to-end time,
\vspace*{-0.1cm}
\begin{equation}\label{eq:cost}
  C \;=\; n_{\mathrm{oracle}}\,\tcall \;+\; n_{\mathrm{pre}}\,t_{\mathrm{pre}} \;+\; T_{\mathrm{pq}}.
\end{equation}
$n_{\mathrm{oracle}}$ counts every oracle call of the method, and $\tcall$
is the measured time of one call. $n_{\mathrm{pre}}$ is the number of
documents that a pre-built proxy scores (the small LLM of \methBARGAIN, or
the relevance model of \methJEVDB, which \methMiqro also uses and we call
the \emph{Jev proxy}), and $t_{\mathrm{pre}}$ is its time for one document.
$T_{\mathrm{pq}}$ is the total time to compute the inputs of the per-query
(pq) proxy, to train it, and to score documents with it.
The clusters of
\methCSV are computed from \emph{embeddings}, fixed-length vectors
computed from each document's text so that similar texts get nearby
vectors. Embeddings and clusters do not depend on the query; they are
computed once per corpus and are excluded from the cost of every
method as in \cite{csv2026}.
One oracle call takes $0.03$ to $0.19$\,s on our corpora
(Table~\ref{tab:corpora}), and the proxies of \methMiqro take at most about $2$\,ms per
document, so oracle calls make up most of its cost.

\section{Plans over Shared Oracle Labels}\label{sec:plans}

We describe every method in this paper, the four existing methods
and \methMiqro, as a \emph{plan}, a physical implementation of one
semantic filter. A plan is built from six operators that run inside the
filter, such as labeling and scoring documents, and may branch and
repeat operators. \S\ref{sec:plans:ops} defines the state and the operators, and
\S\ref{sec:plans:fixed} writes the four existing methods as plans. A plan
with several proxies raises two questions (Table~\ref{tab:rules}), which
Rule~1 (\S\ref{sec:plans:rules}) and Rule~2 (\S\ref{sec:plans:cost}) answer.

\begin{table}[t]
\centering\small
\caption{The two rules that a multi-proxy plan follows. Rule 1 states when a proxy may reuse labels and scores obtained for another proxy; Rule 2 states when the plan takes one more step and when it stops.}\label{tab:rules}
\vspace*{-0.3cm}
\footnotesize\setlength{\tabcolsep}{3pt}
\begin{tabular}{@{}>{\raggedright\arraybackslash}p{0.13\linewidth}>{\raggedright\arraybackslash}p{0.42\linewidth}>{\raggedright\arraybackslash}p{0.39\linewidth}@{}}
\toprule
 & Rule 1 (\S\ref{sec:plans:rules}) & Rule 2 (\S\ref{sec:plans:cost}) \\
\midrule
Question & May a proxy use a label or a score that was obtained for another proxy? & Should the plan take one more step or stop? \\
Asked & whenever a proxy trains, calibrates, or needs a score & at each checkpoint, that is, each time a proxy has been calibrated \\
Test & \emph{calibration}: membership (M), uniformity (U), independence (I)\par\vspace{1.5pt}\emph{training}: no condition\par\vspace{1.5pt}\emph{score}: coverage (S) & take a step $x$ (run a further proxy, or buy more labels) only if the predicted cost of taking $x$ and then stopping, $\Tnext_h(x)$, is below the known cost of stopping now, $\Tstop_h$ \\
Effect & labels bought for one proxy can also train or calibrate later proxies & labels are bought only while one more step is predicted to pay off \\
\bottomrule
\end{tabular}
\vspace*{-0.4cm}
\end{table}

\subsection{State and Operators}\label{sec:plans:ops}

\emph{State.}
At any time during a plan, each document is in exactly one of three
sets.
\begin{itemize}[topsep=2pt,itemsep=1pt,leftmargin=1.2em]
\item $\Lset$, the documents the oracle has labeled. Their answers are
  the oracle labels $y_i$.
\item $\Aset$, the documents a proxy has answered instead of the oracle.
\item $\Rset$, the documents not yet answered. At the start, $\Rset=D$,
  and the plan ends when $\Rset$ is empty.
\end{itemize}
A proxy can answer wrongly. Before a proxy answers a set of
documents, the plan estimates from oracle labels how many of the
answers will be wrong. We call this estimate the \emph{error charge} of the set,
and $E$ is the total error charge of the sets answered so far. A proxy
may answer a set only if $E$ plus the error charge of the set is at most
the error budget $B$.
The budget is thus spent in the order in which proxies answer, and a
proxy that answers early leaves less of the budget to the proxies after it.
\methMiqro makes one exception to this check, when every cluster agrees in the vote
(\S\ref{sec:miqro:sample}).

\emph{Operators.}
Table~\ref{tab:operators} lists the six operators. Sample and Oracle
buy labels. A proxy runs Score, Calibrate, and Answer in this order, and a
per-query proxy runs Train first. A proxy with a score answers by two
thresholds $a<b$ on the score. It answers $0$ for the documents whose
score is below $a$ and $1$ for those at or above $b$. The documents with
a score between $a$ and $b$ form its \emph{band}. The band stays in
$\Rset$ and goes to the oracle if the plan stops with this proxy. A band of $m$ documents costs $m$ oracle calls.

\begin{table}[t]
\centering\small
\caption{Operators of a plan.}\label{tab:operators}
\vspace*{-0.3cm}
\begin{tabular}{@{}p{0.17\columnwidth}p{0.53\columnwidth}p{0.22\columnwidth}@{}}
\toprule
Operator & What it does & Cost \\
\midrule
Sample & picks documents of $\Rset$ to label & negligible \\
Oracle & labels the picked documents, which move from $\Rset$ to
  $\Lset$ & $\tcall$ per document \\
Score & computes a number for each document of $\Rset$ and each
  document of $\Lset$ on which a proxy uses the score &
  per document \\
Train & fits a per-query proxy on oracle labels & grows with
  the number of labels \\
Calibrate & chooses which documents of $\Rset$ the proxy answers instead of the oracle,
  and computes their error charge & negligible \\
Answer & assigns the proxy's answers to the chosen documents; the documents move from
  $\Rset$ to $\Aset$, and their error charge is added to $E$ &
  negligible \\
\bottomrule
\end{tabular}
\vspace*{-0.4cm}
\end{table}

\emph{What the plan records about each label and each score.}
Each existing method buys its labels for its one proxy, so it
records only the value of each label. A plan with several proxies may let
a later proxy reuse the labels and scores obtained for an earlier one,
and whether such a reuse is allowed depends on how the label or the
score was obtained. The plan therefore records one more item for
each label and two items for each score.
\begin{itemize}[topsep=2pt,itemsep=1pt,leftmargin=1.2em]
\item \emph{The draw set of a label.} A label belongs to one document
$d_i$. Besides its value $y_i$, the plan records
the \emph{draw set} $D_\ell\subseteq D$ of the label, the set of
documents from which Sample picked $d_i$ uniformly at random (the whole
corpus, one cluster, or a range of scores). We write the label as the
record $\ell=(i,y_i,D_\ell)$.
\item \emph{The documents a score covers.} A score $s$ is a function
that gives one number $s(d)$ to a document $d$, such as the score of
the Jev proxy or the output of the per-query proxy. $X_s\subseteq D$ is
the set of documents for which $s(d)$ has been computed. A later proxy
that uses $s$ pays only for the documents outside $X_s$.
\item \emph{The training labels of a score.} $T_s$ is the set of labels
on which the model behind $s$ was trained ($T_s=\emptyset$ for a
pre-built proxy). The documents of these labels need not be in $X_s$,
because a model need not score the documents it was trained on. A model is more accurate on the documents it was
trained on, so the labels in $T_s$ are excluded when the errors of this
model are estimated.
\end{itemize}

\subsection{Existing Methods Are Fixed Plans}\label{sec:plans:fixed}

\begin{figure*}[t]
\centering
\includegraphics[width=\textwidth]{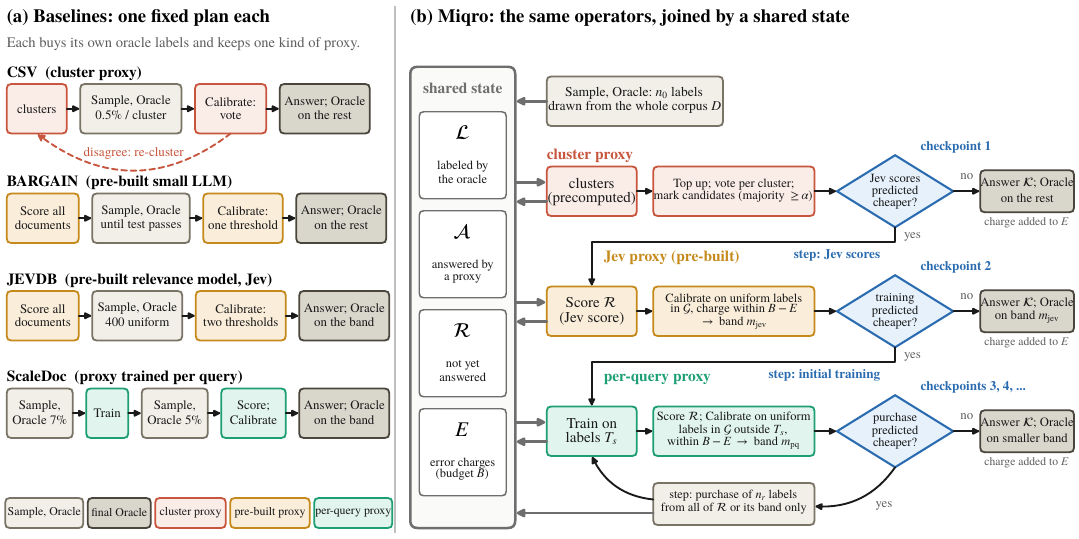}
\vspace*{-0.7cm}
\caption{(a) The four baselines as fixed plans; each labels its own
sample. (b) \methMiqro: one shared state $(\Lset,\Aset,\Rset,E)$, proxies
run in increasing order of the time they add per document, and
a checkpoint (diamond) each time a proxy has been calibrated. A step leads from one checkpoint to the
next. $n_0$ and $n_r$ are numbers of labels bought, $\mJ$ and
$\mP$ the band sizes of the Jev and the per-query proxy, $\Gset$
their region (\S\ref{sec:plans:rules}), and $T_s$ the training labels of the per-query proxy.}\label{fig:overview}
\vspace*{-0.4cm}
\end{figure*}

Writing the four baselines with these operators, as in
Figure~\ref{fig:overview}(a), shows what the four have in common.

\methCSV groups the documents into $k$ clusters by $k$-means on their
embeddings (\S\ref{sec:problem}), labels a fixed fraction of every
cluster, answers a cluster in which the share of one label reaches a
vote threshold, and splits and samples the other clusters again for
at most a fixed number of rounds.
\methJEVDB scores every document with Jev~\cite{wang2026jevdb}, the
relevance model that we call the Jev proxy (\S\ref{sec:problem}), labels
one uniform sample, and calibrates the two thresholds $a<b$ on it.
\methBARGAIN scores every document with a small LLM that gives an
answer and its confidence in that answer, and labels samples until its
statistical test admits a threshold $\tau$ on the
confidence~\cite{bargain2025}, a special case of the two thresholds.
\methScaleDoc labels a sample, trains a proxy on it, and labels a second
sample to calibrate the proxy's thresholds. Each method sends the
documents that its proxy does not answer to the oracle.

Two properties are common to all four. First, the operators and
their order are fixed before the run and are the same for every query.
\methBARGAIN adapts how many labels it buys and \methCSV how many vote
rounds it runs, but neither switches to another kind of proxy during
the run. Second, each method labels its own sample for its one proxy.

\subsection{Rule 1: Reusing Labels and Scores Across Proxies}\label{sec:plans:rules}

This subsection states when one proxy may use a label or a score that was
obtained for another proxy.

\emph{Rule 1: reuse a label or a score in a later proxy if the
conditions below hold.}
As a relational engine reuses its materialized intermediate
results when it re-optimizes a query~\cite{kabra1998midquery}, the plan keeps
the label of every document in $\Lset$ and every score $s$ with its set $X_s$, and a
later proxy reuses the labels and scores instead of paying again.

\begin{figure}[t]
\centering
\includegraphics[width=\linewidth]{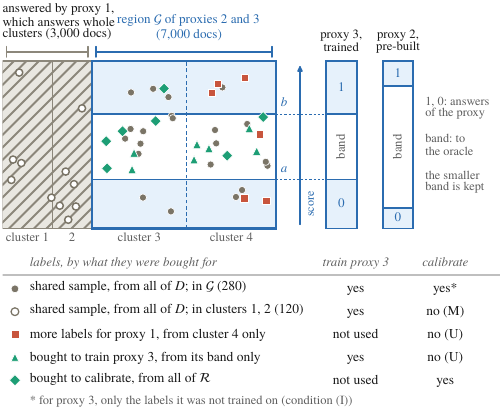}
\vspace*{-0.6cm}
\caption{The running example of Rule~1. The height of a label is
its score under proxy~3. The bars give the answers and the band of each
proxy on $\Gset$. The table says whether each kind of label may train
proxy~3 and be a calibration label (``not used'': allowed, but not used in the example).}\label{fig:regions}
\vspace*{-0.4cm}
\end{figure}

\emph{Running example (Figure~\ref{fig:regions}).}
A corpus $D$ has $10{,}000$ documents in four clusters. The plan first
labels $400$ documents drawn uniformly from $D$, which we call the
\emph{shared sample}. The plan has three proxies. Proxy~1 answers whole
clusters, and in the example proxy~1 answers clusters 1 and 2 before
proxies~2 and~3 calibrate. These clusters hold $3{,}000$ documents and
$120$ of the $400$ labels. Proxy~2 applies thresholds to a pre-built
score and proxy~3 to a score trained on labels. Both answer documents
of clusters 3 and 4 only, which hold $7{,}000$ documents and the other
$280$ labels. Each of the two scores every document of clusters 3
and 4 and calibrates its own thresholds $a<b$, and only the
one with the smaller band answers (the two bars of the figure).

\emph{What a proxy uses a label for.}
A proxy uses oracle labels in two ways (Table~\ref{tab:operators}).
Train fits the model of the proxy to the labels. Calibrate chooses which
documents of $\Rset$ the proxy answers and computes their error charge.
$\Rset$ holds no labeled document, so Calibrate cannot count the
wrong answers of the proxy on $\Rset$. Calibrate counts the wrong answers
instead on a set of labels in $\Lset$, the \emph{calibration labels} of the proxy, and
takes the error rate there as the error rate on $\Rset$. If the proxy is
wrong less often on its calibration labels than on $\Rset$, the error
charge is under-estimated, and the plan can miss the accuracy target without
noticing.

\emph{Which labels may be calibration labels.}
The calibration labels of a proxy must look like the documents of
$\Rset$ that the proxy may answer. Other proxies may answer some
clusters or score ranges, either before this proxy runs or when the plan
stops (as in \methMiqro, \S\ref{sec:miqro:jev}). The \emph{region}
$\Gset$ of the proxy is the set of documents of $\Rset$ and of $\Lset$
outside the clusters and score ranges that other proxies answer, and
the proxy may answer only documents of $\Rset$ in $\Gset$. In the example, proxies~2 and~3 have the same
region, clusters 3 and 4. A label $\ell$ of document $d_i$ may be a
calibration label of a proxy with region $\Gset$ if three conditions
hold. Each
condition excludes one way in which the error rate on the calibration
labels can differ from the error rate on $\Rset$.
\begin{itemize}[topsep=2pt,itemsep=1pt,leftmargin=1.2em]
\item \emph{Condition (M), membership.} $d_i\in\Gset$. The proxy answers
no document outside $\Gset$. Other proxies answer the documents
outside $\Gset$ because these documents are easy, and labels there make
the proxy look more accurate than the proxy is on $\Rset$. In the
example, the $120$ labels in clusters 1 and 2 (hollow circles) violate condition (M) for
proxies~2 and~3.
\item \emph{Condition (U), uniformity.} $D_\ell\supseteq\Rset$ for the current $\Rset$, that is,
$\ell$ was drawn uniformly from a set that contains every document of
$\Rset$. When $\ell$ was drawn, $d_i$ and every document now in $\Rset$
had the same chance of being picked. The proxy is therefore wrong on
such labels about as often as on $\Rset$, and a draw set larger than
$\Rset$, such as $D$, is allowed. In Figure~\ref{fig:regions}, the grey
dots in clusters 3 and 4 ($D_\ell=D$) and the green diamonds (drawn from
$\Rset$) satisfy (U). The red squares and the green triangles violate
(U). The red squares were drawn inside cluster 4 to add votes for
proxy~1 and miss cluster 3. The green triangles were drawn inside the
band to train proxy~3 and miss the documents that proxy~3 answers, those
outside its band.
\item \emph{Condition (I), independence.} $\ell\notin T_s$ for every
score $s$ that the proxy uses, that is, no model behind such a score was
trained on $\ell$. Proxy~3 is trained on some of the labels of the shared sample,
so only the labels in $\Gset$ that proxy~3 was not trained on may
be its calibration labels. Proxy~2 is pre-built ($T_s=\emptyset$), so all
$280$ labels of the shared sample in $\Gset$ may be its calibration
labels.
\end{itemize}

\emph{Training a proxy on a label.}
A label used only for training takes no part in computing the error
charge, so Rule~1 sets no accuracy condition for training. A label
outside the region of a proxy, such as the $120$ labels in clusters 1
and 2 for proxy~3, may therefore train proxy~3 although the label
may not be a calibration label of proxy~3.

\emph{Reusing a score in a proxy.}
The fourth condition of Rule~1 concerns a score $s$ instead of a label.
\begin{itemize}[topsep=2pt,itemsep=1pt,leftmargin=1.2em]
\item \emph{Condition (S), coverage.} $d_i \in X_s$. For a document of $X_s$, a
proxy reuses the value $s(d_i)$ at no cost, as the score to which the
proxy applies its thresholds or as an input of its model. The plan
computes $s(d_i)$ only for the documents of $\Gset\setminus X_s$. In
the example, proxy~2 applies its thresholds to its score, and proxy~3
takes the same score as an input of its model at no further cost.
\end{itemize}

By condition (U), a label can be a calibration label of more proxies the larger its
draw set is. Labels drawn from the whole corpus before any proxy
has answered, like the shared sample of the example, satisfy condition
(U) for every proxy, although (M) and (I) can still exclude some of
these labels for a given proxy.

\subsection{Rule 2: Taking a Step Only If Its Predicted Cost Is Lower}\label{sec:plans:cost}

Rule~1 makes it cheap to run a further proxy. This subsection
states when the plan should do so, or buy more labels, instead of
stopping.

\emph{Rule 2: take one more step only if it is predicted to lower
the end-to-end cost.}
Rule~2 compares the known cost of stopping now
(Eq.~(\ref{eq:stopnow})) with the predicted cost of taking one step and
then stopping (Eq.~(\ref{eq:extend})).

\emph{Cost of stopping now.}
The decision is made at \emph{checkpoints}, the diamonds of
Figure~\ref{fig:overview}(b). A checkpoint comes each time the plan
has calibrated a proxy and so knows which documents
each proxy can answer. At
checkpoint $h$, the plan knows the cost $C_h$ it has paid so far
(Eq.~(\ref{eq:cost}) on the operators run so far). The plan also knows
$m_h$, the number of documents that would go to the oracle if the plan
stopped now. With one calibrated proxy, $m_h$ is the size of its band.
With several calibrated proxies, the plan specifies which proxies
answer at a stop, and $m_h$ is the number of documents of $\Rset$ that
none of these proxies answers (\S\ref{sec:miqro:jev} for \methMiqro).
If the plan stops now, the query costs
\begin{equation}\label{eq:stopnow}
  \Tstop_h \;=\; C_h + \tcall\, m_h .
\end{equation}

\emph{Steps.}
Instead of stopping, the plan can take a \emph{step}, a sequence of
operators of Table~\ref{tab:operators} that starts at a checkpoint and
ends at the next one. A step either runs a proxy that has not
run yet, by running its Train, Score, and Calibrate on labels the plan
already holds, or buys more labels with Sample and Oracle for a proxy
that has run, and then trains or calibrates this proxy again.

\emph{Predicted cost of a step.}
Before running a candidate step $x$, the plan computes the price
of the step,
\[
  \price(x) \;=\; \tcall\,n(x) + T(x),
\]
where $n(x)$ is the number of labels the step buys and
$T(x)$ is the total time of its Train and its Score,
and predicts $\hat m_{h+1}(x)$, the value of $m_{h+1}$ after the step. The plan takes the
step only if
\begin{equation}\label{eq:extend}
  \Tnext_h(x) \;=\; C_h + \price(x) + \tcall\,\hat m_{h+1}(x) \;<\; \Tstop_h .
\end{equation}
$\Tnext_h(x)$ is the predicted cost of the query if the plan takes
step $x$ and then stops. When several steps are possible, the plan
considers only the one with the lowest $\Tnext_h(x)$. The labels in $\Lset$ were paid for before
checkpoint $h$ and are reused under Rule~1. $\price(x)$ counts only
the $n(x)$ new labels, and switching to another proxy mid-query needs no
new sample.

\emph{One step ahead, and the cost of a wrong prediction.}
Rule~2 does not search sequences of several steps, because the
prediction for a second step would rest on the predicted band of the
first step and not on a measured band. A step that pays off only
together with later steps is therefore missed.

The cost of a wrong prediction is bounded. A step that runs a new proxy on
labels already held leaves $\Rset$ unchanged. The plan can still stop
as it could before the step, and the step costs at most its price more
than stopping at checkpoint $h$. A step that buys labels costs at most
$\tcall\,(m_{h+1}-\hat m_{h+1}(x))$ more than stopping at checkpoint $h$,
where $m_{h+1}$ is the band measured after the step.

\emph{Adding a proxy.}
A plan can run a further proxy under the two rules once five things are
specified for it:
\begin{enumerate*}[label=(\arabic*)]
\item its region $\Gset$ (\S\ref{sec:plans:rules}) and the clusters or
  score ranges that it answers,
\item the draw set $D_\ell$ of each label that the proxy buys,
\item the training labels $T_s$ and the covered documents $X_s$ of its
  score $s$,
\item the price $\price(x)$ of each of its steps, and
\item a prediction $\hat m_{h+1}(x)$ of the band after each step.
\end{enumerate*}
Items (1) to (3) determine, by Rule~1, which
labels and scores the proxies may share, and
items (4) and (5) let Rule~2 decide each step of the new proxy.

\section{Miqro}\label{sec:miqro}

We propose \methMiqro, the plan that applies the two
rules of \S\ref{sec:plans} to three existing kinds of proxy.

\emph{Why three proxies.}
\methMiqro combines the cluster proxy of \methCSV, the pre-built proxy
of \methJEVDB (the Jev proxy), and a per-query proxy, because no single
proxy suits every query. At $\alpha=0.9$, the plan stops after the cluster
vote on $17$ of our $120$ queries and keeps the Jev proxy on $43$ and the
per-query proxy on $60$ (\S\ref{sec:exp:decisions}). The cluster proxy
needs no score and can answer the whole corpus when most documents of
every cluster share the same label.
The Jev proxy needs no label of the predicate and scores a document in
at most about 1 ms. When the oracle can label the Jev band
faster than the per-query proxy trains, the plan stops without any
training.
The per-query proxy is trained on labels of the predicate and adapts to
a predicate or an oracle on which the Jev scores are inaccurate, at the
cost of labels and training time. The per-query proxy also takes the
Jev score as an input, and its training labels only have to correct the
Jev score (\S\ref{sec:miqro:proxy}).

\emph{Plan.}
Figure~\ref{fig:overview}(b) and Algorithm~\ref{alg:miqro} show the
plan. \methMiqro first labels the shared sample (top of the figure).
The three lanes below the shared sample are the three proxies, in
increasing order of the time they add per document. Rule~2 decides after each
proxy whether the plan goes on. Checkpoint 1 comes after the cluster vote,
checkpoint 2 after the Jev proxy, and checkpoints 3, 4, \dots after each
training or purchase for the per-query proxy.

\begin{algorithm}[t]
\caption{\methMiqro for predicate $q$ and accuracy target $\alpha$}\label{alg:miqro}
\small
\begin{algorithmic}[1]
\State $B\gets(1-\alpha)|D|$ \Comment{error budget}
\State $\Lset,\Aset\gets\emptyset$;\ $\Rset\gets D$;\ $E\gets 0$;\ $\mathcal{C}\gets\emptyset$ \Comment{state (\S\ref{sec:plans:ops})}
\State $\Uset\gets$ Sample$(n_0)$ from $D$; Oracle$(\Uset)$\label{alg:sample0} \Comment{shared sample (\S\ref{sec:miqro:sample})}
\For{each cluster $c$} \Comment{vote, do not answer yet}
  \State Sample and Oracle until $c$ has $n_c$ labels \Comment{top-up (\S\ref{sec:miqro:sample})}
  \State \textbf{if} a share $\ge\alpha$ of the labels in $c$ agrees \textbf{then} $\mathcal{C}\gets\mathcal{C}\cup\{c\}$\label{alg:vote}
\EndFor
\State $\mathcal{F}\gets\{\mathcal{K}\subseteq\mathcal{C}:\sum_{c\in\mathcal{K}}e_c\le B\}$\label{alg:m0} \Comment{feasible sets}
\State $\mathcal{K}_1\gets\mathcal{C}$ if $\mathcal{C}$ has every cluster, else $\arg\min_{\mathcal{K}\in\mathcal{F}}|\Rset\setminus\mathcal{K}|$
\State $m_1\gets|\Rset\setminus\mathcal{K}_1|$ \Comment{checkpoint 1; $x_1$: Jev}
\State \textbf{if} $\tcall\,m_1\le\price(x_1)$ \textbf{then} Answer $\mathcal{K}_1$; Oracle($\Rset$); \textbf{return}\label{alg:cp0}
\State Score $\Rset$ with the Jev proxy\label{alg:jev} \Comment{\S\ref{sec:miqro:jev}}
\State $\mJ^{*}\gets\min_{\mathcal{K}\in\mathcal{F}}\mJ(\mathcal{K})$\label{alg:mjstar} \Comment{Jev band if $\mathcal{K}$ is answered}
\If{$\tcall\,\mJ^{*} > \price(x_2)$}\label{alg:cp1} \Comment{checkpoint 2; $x_2$: initial training}
  \State Train the per-query proxy on $\frac{1}{3}$ of $\Uset$; Score $\Rset$\label{alg:train1} \Comment{\S\ref{sec:miqro:proxy}}
  \State Calibrate the per-query proxy on the other $\frac{2}{3}$ of $\Uset$\label{alg:cal1}
  \Loop \Comment{checkpoints $h=3,4,\dots$; at most $8$ purchases}
    \State $x\gets$ training or calibration purchase of $n_r$ labels\label{alg:pick}
    \Statex \hspace{3.6em}with the lower predicted cost $\Tnext_h(x)$ (Eq.~\ref{eq:extend}, \S\ref{sec:miqro:proxy})
    \State \textbf{if} $\Tnext_h(x)\ge\Tstop_h$ \textbf{then break}\label{alg:break} \Comment{stopping costs less}
    \State Sample $n_r$ from the band (training) or from $\Rset$; Oracle
    \State \textbf{if} $x$ is a training purchase \textbf{then} Train; Score $\Rset$\label{alg:retrain}
    \State Calibrate both proxies\label{alg:calboth} \Comment{new $\mJ$, $\mP$}
  \EndLoop
\EndIf
\State $\mathcal{K}\gets\arg\min_{\mathcal{K}\in\mathcal{F}}\min(\mJ(\mathcal{K}),\mP(\mathcal{K}))$\label{alg:finish} \Comment{\S\ref{sec:miqro:finish}}
\State Answer the clusters of $\mathcal{K}$ by their majority labels
\State The proxy with the smaller band answers outside its band
\State Oracle(this band)\label{alg:answer}
\end{algorithmic}
\end{algorithm}

\subsection{Labeling the Shared Sample and Voting on Each Cluster}\label{sec:miqro:sample}

\methMiqro first labels one uniform sample of documents, the
\emph{shared sample} $\Uset$ (Figure~\ref{fig:overview}(b), top), and votes
on each cluster (lines~\ref{alg:sample0}--\ref{alg:cp0} of
Algorithm~\ref{alg:miqro}).

\methMiqro uses the $k=4$ clusters of \methCSV~\cite{csv2026},
computed once per corpus from the document embeddings
(\S\ref{sec:problem}). Unlike \methCSV, \methMiqro votes once and does
not re-cluster, because re-clustering buys a new sample in every smaller
cluster. A cluster that the cluster proxy cannot answer is left to the
Jev and the per-query proxy, which use the labels the plan already
holds. The vote of a cluster $c$ needs
$n_c=\max(\lceil \xi|c|\rceil, n_{\min})$ labels, with $\xi=0.005$ and
$n_{\min}=100$. The shared sample $\Uset$ has $n_0=\sum_c n_c$ documents
drawn uniformly from $D$. On a corpus of $10$K documents, $n_c=100$ for
each of the four clusters and $n_0=400$. A cluster $c$ receives about
$n_0|c|/|D|$ labels of the shared sample, and a cluster that receives fewer than
$n_c$ is topped up with labels drawn uniformly inside it.

A cluster is a \emph{candidate} if at least a fraction $\alpha$ of the
labels in $c$ have the same value, the \emph{majority label} of $c$.
We write $\mathcal{C}$ for the set of candidate clusters. Answering a
candidate cluster $c$ with its majority label adds an error charge $e_c$
to $E$ (\S\ref{sec:plans:ops}). The share of minority labels in $c$
estimates how often this answer is wrong, but an estimate from about
$100$ labels can be too low, and the plan would then exceed the error
budget without noticing. \methMiqro therefore computes $e_c$ as the
number of documents of $c$ in $\Rset$ times an \emph{upper bound} of the
error rate, the Clopper--Pearson
bound~\cite{clopper1934use} at confidence $1-\delta=0.95$.

Unlike \methCSV, \methMiqro does not answer a candidate cluster right
after the vote, unless every cluster is a candidate (checkpoint 1 below). Answering cluster $c$ adds $e_c$ to $E$, while a later
proxy might answer the documents of $c$ with fewer wrong answers. All
unlabeled documents therefore stay in $\Rset$, and the clusters to
answer are chosen when the run ends (\S\ref{sec:miqro:finish}).

\emph{Checkpoint 1 (lines~\ref{alg:m0}--\ref{alg:cp0}).}
The plan can already stop after the vote, answer a set $\mathcal{K}_1$
of clusters, and send the other documents
of $\Rset$ to the oracle. Let $m_1$ be the number of these other documents.
A set $\mathcal{K}\subseteq\mathcal{C}$ is \emph{feasible} if its error
charges fit in $B$. If every cluster is a candidate, $\mathcal{K}_1=\mathcal{C}$
and $m_1=0$. Otherwise, $\mathcal{K}_1$ is the feasible set that leaves the
fewest documents. The next step
$x_1$ scores $\Rset$ with the Jev proxy, and its price $\price(x_1)$ is the
time of this scoring. The Jev band is not known yet, and \methMiqro predicts
the most favorable value, $\hat m_2(x_1)=0$. By Eq.~(\ref{eq:extend}), the
plan stops if $\tcall\,m_1\le\price(x_1)$. In our runs, this happens only
when every cluster is a candidate.

\emph{Why this stop does not check the error budget.}
If every cluster is a candidate, \methMiqro answers all clusters even if
$\mathcal{C}$ is not feasible. The check is needed when another proxy answers the rest of the corpus.
That proxy sets its thresholds so that its own error charge uses up the
budget that the clusters leave, $B-E$ (\S\ref{sec:miqro:jev}). If the
clusters then make more wrong answers than their charges, the total can
exceed $B$. When the clusters answer every document, no other proxy uses the
budget, and the plan meets the target if the majority labels are wrong on at
most $B$ documents. If they are wrong on more than $B=(1-\alpha)|D|$
documents, they are wrong on more than a fraction $1-\alpha$ of at least one
cluster, and the $100$ or more labels of this cluster must still pass the
vote. At $\alpha=0.9$, a cluster in which $15\%$ of the documents differ from
the majority label passes with probability $0.10$, and one with $20\%$ with
probability $0.006$. A stop that misses the target by much is thus unlikely.
Requiring $\mathcal{C}$ to be feasible as well is too conservative, because an
error charge is an upper bound. On one \dsIMDB query, the error charges of the four clusters add up
to $14{,}449$, above $B=10{,}000$, although only
$8{,}593$ answers are wrong. With this requirement, the plan could not stop at
checkpoint 1 on this query and would take $371$\,s instead of $52$\,s. At $\alpha=0.9$, \methMiqro stops at checkpoint 1
on $17$ of the $120$ queries, and all $17$ meet the target
(\S\ref{sec:exp:decisions}). We also redrew the
sample $1{,}000$ times for each query and each of the six accuracy targets of
\S\ref{sec:exp:robust}. Of the $164{,}664$ draws that stopped at checkpoint 1,
only $72$ ($0.04\%$) missed the target.

\subsection{Scoring with the Jev Proxy and Computing the Band at a Stop}\label{sec:miqro:jev}

This subsection describes the Jev proxy and the band that goes to the
oracle if the plan stops (lines~\ref{alg:jev}--\ref{alg:mjstar}).

\emph{The Jev proxy.}
For a (predicate, document) pair, the relevance model of
\methJEVDB~\cite{wang2026jevdb} estimates the probability that the
document satisfies the predicate, and we call this estimate the
\emph{Jev score}. Computing a Jev score takes $0.10$ to $1.12$\,ms per
document on our corpora, $21$ to $41$ times less than the small LLM from
which \methBARGAIN obtains a score of this kind. The Jev proxy needs no
oracle label to score a new predicate, and \methMiqro runs the Jev proxy
if the plan does not stop at checkpoint 1, at the cost of one pass over $\Rset$.

\emph{Calibrate.}
The Jev proxy and the per-query proxy choose their two thresholds $a<b$
(\S\ref{sec:plans:ops}) by the same rule. For a pair $a<b$, the
calibration labels (\S\ref{sec:plans:rules}) with a score below $a$ show
how often the answer $0$ is wrong, and the calibration labels with a
score at or above $b$ show how often the answer $1$ is wrong. As for a cluster (\S\ref{sec:miqro:sample}),
the error charge on each side is the upper bound of the error rate times
the number of documents of $\Rset$ on that side. Among the pairs whose
error charge fits in the error budget left, $B-E$, Calibrate returns
the pair with the smallest band. The calibration labels of the Jev
proxy are the labels of the shared sample. We write $\mJ$ and $\mP$ for the band sizes of the Jev and the per-query proxy.

\emph{Why the Jev proxy is not enough.}
Jev was trained
neither on this predicate nor on labels of this oracle. On some queries,
documents with labels $1$ and $0$ receive similar Jev scores, and the
Jev band is wide. \methMiqro has the per-query proxy for such queries
(\S\ref{sec:miqro:proxy}).

\emph{Why $E$ is not a guarantee.}
For one pair $a<b$ chosen in advance, the error charge is at least
the number of wrong answers of the proxy on $\Rset$ with probability
$1-\delta$. Calibrate, however, computes the error charge of every pair and keeps the pair with
the smallest band. The kept pair is more likely to be one whose
calibration labels show, by chance, fewer errors than the proxy makes on
$\Rset$, and the error charge of this pair can then be too low. The cluster proxy
has the same effect, because it answers the clusters whose labels
happen to agree. We therefore do not claim $E$ as a formal
bound on the number of wrong answers, and \S\ref{sec:exp:acc} reports the misses.

\emph{The band if the plan stops.}
The cluster proxy has not answered yet, and the plan can still choose
which candidate clusters to answer. The choice changes the bands. If
the clusters of a set $\mathcal{K}\subseteq\mathcal{C}$ are answered with their majority
labels, their error charges $e_c$ are added to $E$ and their documents
leave $\Rset$. The Jev and the per-query proxy are then calibrated again
on the documents left in $\Rset$, with the budget left and with the
calibration labels outside $\mathcal{K}$ only (condition (M),
\S\ref{sec:plans:rules}). We write $\mJ(\mathcal{K})$ and
$\mP(\mathcal{K})$ for the two resulting bands, with
$\mJ=\mJ(\emptyset)$ and $\mP=\mP(\emptyset)$. Computing these bands
needs no new score and no retraining.

At checkpoint 2, the number $m_2$ of documents that go to the oracle if
the plan stops (Eq.~(\ref{eq:stopnow})) is the smallest Jev band
$\mJ^{*}=\min_{\mathcal{K}}\mJ(\mathcal{K})$ over the feasible sets
$\mathcal{K}$ (\S\ref{sec:miqro:sample}; at most $2^k=16$ sets). From checkpoint
3 on, $m_h$ is the smaller of $\mJ$ and $\mP$, with no cluster answered. If the per-query proxy is not trained, $\mP=\infty$. When the plan stops, it also answers the best feasible set of clusters (\S\ref{sec:miqro:finish}), so it sends at most $m_h$ documents to the oracle.

\subsection{Training a Per-Query Proxy and Buying More Labels}\label{sec:miqro:proxy}

This subsection describes the per-query proxy and
lines~\ref{alg:cp1}--\ref{alg:calboth} of
Algorithm~\ref{alg:miqro}, which decide when to train this
proxy and how many labels to buy for it.

\emph{The per-query proxy.}
Like the proxy of \methScaleDoc, the per-query proxy is a model trained
on the oracle labels of one query. \methScaleDoc's proxy turns the
predicate and the document into one vector each and scores the pair by
the cosine of the two vectors. In passage ranking, a
\emph{cross-encoder}, which reads the two inputs together, ranks more
accurately than such a model, because the two inputs interact in every
layer and not only in a final cosine~\cite{nogueira2019passage}. The
per-query proxy has two parts. The first part is therefore a
cross-encoder that reads the embeddings of the predicate and of the
document together and outputs a score. The second part is a small
network whose inputs are this score and the Jev score of the document,
and its output is the score of the per-query proxy. With the Jev score
as an input, the per-query proxy does not learn the predicate from
nothing, and \methMiqro is $10\%$ to $25\%$ slower without this input
(\S\ref{sec:exp:ablation}). Both parts are trained on the training
labels.

\emph{Checkpoint 2 (line~\ref{alg:cp1}).}
At checkpoint 2, Rule~2 decides whether to take the \emph{initial training} $x_2$, a
step that trains the per-query proxy on one third of the shared sample
and calibrates the proxy on the other two thirds
(lines~\ref{alg:train1}--\ref{alg:cal1}). This third is the first set
of training labels $\Tset$ (\S\ref{sec:plans:ops}) of the per-query proxy, and the initial training
buys no label. The price $\price(x_2)$ is the time to train the
proxy and to score $\Rset$. No band of the per-query proxy has been
measured yet, and \methMiqro predicts the most favorable value,
$\hat m_{3}(x_2)=0$. Eq.~(\ref{eq:extend}) then becomes the
test of line~\ref{alg:cp1}, and the plan trains the per-query proxy
only if labeling the Jev band takes longer than the initial training. An initial
training that does not pay off loses at most its price
(\S\ref{sec:plans:cost}).

\emph{Purchases (lines~\ref{alg:pick}--\ref{alg:calboth}).}
From checkpoint 3 on, each step buys $n_r=|\Tset|$ labels. A
\emph{training purchase} draws the $n_r$ labels uniformly from the band
of the per-query proxy, where the proxy is least certain, adds the
labels to $\Tset$, and retrains the proxy (line~\ref{alg:retrain}). A
training purchase doubles $\Tset$, and the number of retrainings grows
only with the logarithm of the number of labels bought. A
\emph{calibration purchase} draws the $n_r$ labels uniformly from
$\Rset$ and adds the labels to the calibration labels of both proxies.
After either purchase, the bought documents leave $\Rset$, and both
proxies are calibrated again (line~\ref{alg:calboth}). At each
checkpoint, \methMiqro predicts $\Tnext_h(x)$ for both purchases and
keeps the purchase with the lower value (line~\ref{alg:pick}). The plan
stops if this value is not below $\Tstop_h$ (line~\ref{alg:break}), or after $8$ purchases.

\emph{Predicting the cost of a purchase.}
$\Tnext_h(x)$ needs the price $\price(x)$ and the band
$\hat m_{h+1}(x)$ after the purchase. The price is $\tcall\,n_r$ plus,
for a training purchase, the time to retrain the proxy and to score
$\Rset$, which grows linearly with the number of training labels and of
documents. The two purchases shrink the band for different reasons. A
calibration purchase leaves the proxy unchanged, but more calibration
labels lower the upper bound of the error rate
(\S\ref{sec:miqro:sample}). \methMiqro reruns Calibrate as if the
per-query proxy had $n_r$ more calibration labels with the error rates
observed on its current calibration labels. A training purchase improves
the proxy. The band of a trained model shrinks roughly as a power of
the number of training labels~\cite{hestness2017deep}, and \methMiqro
fits this curve to the bands measured after the initial training and the
earlier training purchases. The fit needs at least two trainings. Before the first training
purchase, the proxy has been trained only once (the initial training), so
\methMiqro predicts the most favorable band, $\hat m_{h+1}(x)=0$.

\begin{figure}[t]
\centering
\includegraphics[width=\linewidth]{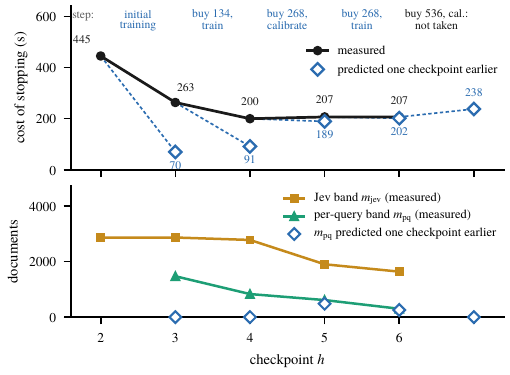}
\vspace*{-0.6cm}
\caption{One run of \methMiqro (\dsPubMed, query 8). Filled markers are
measured at a checkpoint. A hollow diamond is the value predicted one
checkpoint earlier, for the step named at the top; the step is taken if the
dotted line falls.}\label{fig:example}
\vspace*{-0.4cm}
\end{figure}

\emph{Example run.}
Figure~\ref{fig:example} follows one run (\dsPubMed, query 8) from checkpoint 2 on,
where stopping would cost $\Tstop_2=445$\,s (Jev band $2{,}861$). For each
step, we give the cost of stopping after it, as predicted before the step and
as measured after it. The initial training is predicted at $70$\,s (band $0$)
and measured at $263$\,s (band $1{,}469$), and the first purchase, of $134$
training labels, at $91$\,s and $200$\,s. Both predictions assume the most
favorable band and are too low, but both steps lower the cost of stopping. The
next two purchases, of $268$ calibration and $268$ training labels, are
predicted at $189$\,s and $202$\,s and measured at $207$\,s each.
At checkpoint 6, one more purchase is predicted at $238$\,s, above $\Tstop_6=207$\,s, and
\methMiqro stops with the per-query proxy. The query takes $207$\,s,
against $445$\,s with the Jev proxy alone.

\subsection{Choosing the Clusters to Answer and the Proxy to Keep}\label{sec:miqro:finish}

This subsection describes how \methMiqro answers the documents left in
$\Rset$ when the plan stops (lines~\ref{alg:finish}--\ref{alg:answer}).

\emph{Which clusters to answer and which proxy to keep.}
\methMiqro compares the bands $\mJ(\mathcal{K})$ and $\mP(\mathcal{K})$
(\S\ref{sec:miqro:jev}) over the feasible sets $\mathcal{K}$
(\S\ref{sec:miqro:sample}) and keeps the set $\mathcal{K}$
with the smallest band. The cluster proxy answers the clusters of
$\mathcal{K}$ with their majority labels. Of the Jev and the per-query
proxy, the proxy with the smaller band answers the documents of $\Rset$
outside its band, and this band goes to the oracle. After a stop at
checkpoint 1, the cluster proxy answers $\mathcal{K}_1$, and all other documents go to the oracle.

\subsection{Reusing Labels and Scores Across the Three Proxies}\label{sec:miqro:carry}

The three proxies are proxies 1 to 3 of the running example
(Figure~\ref{fig:regions}). The shared sample $\Uset$ serves all three; the
per-query proxy trains on one part of $\Uset$ and calibrates on the other
(condition (I)). Labels in the answered clusters $\mathcal{K}$ train the
per-query proxy but calibrate neither proxy (condition (M)). Top-up
labels serve only the vote and labels of training purchases only training
(condition (U)), while labels of calibration purchases calibrate both
proxies. The per-query proxy takes the Jev score as an input at no cost
(condition (S)).

\section{Evaluation}\label{sec:exp}

We evaluate the end-to-end time of \methMiqro (\S\ref{sec:exp:e2e}), its
accuracy (\S\ref{sec:exp:acc}), the effect of different accuracy targets, oracles, and
settings (\S\ref{sec:exp:robust}), the saving of each part
(\S\ref{sec:exp:ablation}), and its run-time decisions
(\S\ref{sec:exp:decisions}).

\subsection{Setup}\label{sec:exp:setup}

We compare \methMiqro with the four baselines on six corpora, with the same oracle labels for every method.

\emph{Corpora and queries.}
Table~\ref{tab:corpora} lists the six corpora. \dsPubMed, \dsGovReport,
and \dsBigPatent are the corpora of \methScaleDoc~\cite{scaledoc};
\dsTwitter, \dsToxic, and \dsIMDB add short informal text and corpora of
up to $100$K documents. Each corpus has $20$ predicates that we generated.

\begin{table}[t]
\centering\small
\caption{Corpora. Tokens are the mean prompt length per document;
$\tcall$ is the time of one oracle call.}
\label{tab:corpora}
\vspace*{-0.3cm}
\begin{tabular}{@{}llrrr@{}}
\toprule
Corpus & Documents & $N$ & Tokens & $\tcall$ (s) \\
\midrule
\dsPubMed & biomedical abstracts & 10,036 & 510 & 0.132 \\
\dsGovReport & government reports & 10,036 & 718 & 0.186 \\
\dsBigPatent & patents & 10,035 & 233 & 0.060 \\
\dsTwitter & posts & 24,783 & 124 & 0.032 \\
\dsToxic & comments & 50,000 & 159 & 0.041 \\
\dsIMDB & movie reviews & 100,000 & 393 & 0.101 \\
\bottomrule
\end{tabular}
\vspace*{-0.4cm}
\end{table}

\emph{Oracle.}
The oracle is \oracleLLM by default.
\S\ref{sec:exp:robust} also uses three more
oracles, \gemmaLLM, \bigLLM, and GPT-4o-mini. To measure accuracy,
each oracle labels all documents of the corpora on which we evaluate it,
for each of the $20$ predicates: six corpora for \oracleLLM and
\gemmaLLM, five for \bigLLM (all but \dsIMDB), and \dsPubMed for
GPT-4o-mini. With \oracleLLM only, these are $4.1$ million labels and about
$93$ hours.

\emph{Hardware.}
\oracleLLM and \gemmaLLM are served on two NVIDIA A100 GPUs with
$80$\,GB each, and \bigLLM on eight. GPT-4o-mini is called through its
API. For every method, proxy training and scoring run on one NVIDIA
V100 GPU with $32$\,GB. We followed the end-to-end time measurement over GPUs of \methScaleDoc \cite{scaledoc}.

\emph{Methods.}
\methCSV, \methBARGAIN, and \methScaleDoc run with the configuration of
their papers.
\methCSV~\cite{csv2026} uses $k=4$ clusters, samples
$\max(\lceil 0.005|c|\rceil,100)$ documents per cluster, decides a
cluster at vote share $\alpha$, and re-clusters at most three times.
\methBARGAIN~\cite{bargain2025} uses \proxyLLM as its scoring model.
\methScaleDoc~\cite{scaledoc} trains its proxy on $7\%$ of the corpus
and calibrates on $5\%$.
\methJEVDB~\cite{wang2026jevdb} calibrates its two thresholds on $400$
uniformly sampled labels. We do not run JEVDB-Flash, which takes no
accuracy target. \methJEVDB and \methMiqro use the same Jev
scores, computed with Jev version 1.13.0.
\methMiqro uses the settings of \S\ref{sec:miqro} on every corpus, with
$\delta=0.05$; no value is set per corpus.

\emph{Accuracy target.}
The accuracy target is $\alpha=0.9$ unless stated otherwise; \S\ref{sec:exp:robust} varies $\alpha$ from $0.70$ to $0.95$.

\subsection{End-to-End Time}\label{sec:exp:e2e}

Table~\ref{tab:e2e} reports the mean end-to-end time of all methods over the $20$
queries of each corpus. \methMiqro is the fastest method on every corpus,
$1.4\times$ (\dsPubMed) to $2.4\times$ (\dsToxic) faster than the best
baseline of that corpus, which is \methJEVDB on \dsPubMed, \dsGovReport, and \dsIMDB and
\methScaleDoc on \dsTwitter, \dsBigPatent, and \dsToxic.

\begin{table*}[t]
\centering\small
\caption{Mean end-to-end time in seconds over $20$ queries, mean
oracle calls, and the number of queries that meet the accuracy target
$\alpha=0.9$ (met). ``Fastest per query'' takes, for each query, the fastest
of the four baselines.}\label{tab:e2e}
\vspace*{-0.3cm}
\footnotesize\setlength{\tabcolsep}{2.6pt}
\begin{tabular}{@{}l rrr rrr rrr rrr rrr rrr@{}}
\toprule
& \multicolumn{3}{c}{\dsPubMed} & \multicolumn{3}{c}{\dsGovReport} & \multicolumn{3}{c}{\dsBigPatent} & \multicolumn{3}{c}{\dsTwitter} & \multicolumn{3}{c}{\dsToxic} & \multicolumn{3}{c}{\dsIMDB} \\
\cmidrule(lr){2-4}\cmidrule(lr){5-7}\cmidrule(lr){8-10}\cmidrule(lr){11-13}\cmidrule(lr){14-16}\cmidrule(lr){17-19}
Method & time & calls & met & time & calls & met & time & calls & met & time & calls & met & time & calls & met & time & calls & met \\
\midrule
\methCSV      & 914.8 & 6,933 & 19 & 1,250.6 & 6,737 & 19 & 255.5 & 4,239 & 20 & 483.9 & 15,039 & 20 & 1,352.8 & 32,918 & 20 & 6,923.1 & 68,231 & 20 \\
\methBARGAIN  & 579.8 & 3,144 & 20 & 639.4 & 2,194 & 20 & 209.1 & 2,218 & 17 & 455.7 & 11,077 & 20 & 1,074.7 & 19,924 & 20 & 4,997.6 & 36,798 & 20 \\
\methScaleDoc & 499.0 & 3,703 & 20 & 676.0 & 3,586 & 20 & 167.2 & 2,602 & 20 & 255.2 & 7,185 & 20 & 679.8 & 15,350 & 20 & 3,316.3 & 31,778 & 20 \\
\methJEVDB    & 240.5 & 1,799 & 20 & 464.7 & 2,422 & 20 & 180.3 & 2,819 & 20 & 320.4 & 9,712 & 19 & 763.9 & 18,305 & 20 & 2,735.6 & 26,445 & 18 \\
\midrule
Fastest per query & 224.1 & -- & -- & 387.5 & -- & -- & 110.9 & -- & -- & 203.0 & -- & -- & 518.8 & -- & -- & 2,212.0 & -- & -- \\
\textbf{\methMiqro} & \textbf{170.9} & 1,208 & 20 & \textbf{269.1} & 1,359 & 19 & \textbf{87.3} & 1,296 & 19 & \textbf{128.7} & 3,551 & 20 & \textbf{282.3} & 6,091 & 20 & \textbf{1,167.1} & 10,779 & 20 \\
\bottomrule
\end{tabular}
\vspace*{-0.3cm}
\end{table*}

\begin{figure*}[t]
\centering
\includegraphics[width=\textwidth]{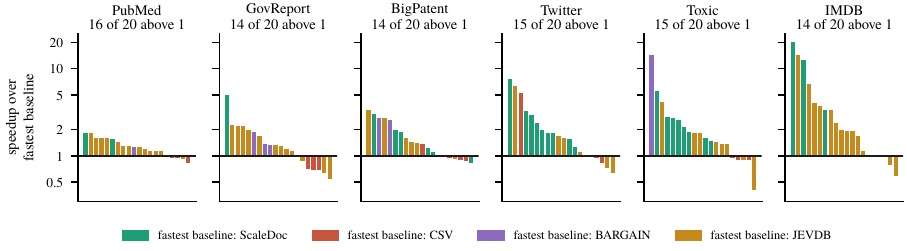}
\vspace*{-0.5cm}
\caption{Per query, the speedup of \methMiqro over the fastest baseline on
the same query (the time of that baseline divided by \methMiqro's time),
sorted; the bar color names that baseline. Above $1$, \methMiqro is faster.}\label{fig:envelope}
\vspace*{-0.3cm}
\end{figure*}

\emph{Per query.}
The row ``fastest per query'' assumes a user who knows in advance which
baseline is fastest on each query. \methMiqro is still $1.3\times$ (\dsBigPatent) to $1.9\times$ (\dsIMDB)
faster in mean time. Figure~\ref{fig:envelope} shows the speedup per query.
\methMiqro is faster than the fastest baseline on $14$ to $16$
of the $20$ queries of each corpus. On the other $32$ queries, the fastest baseline is \methCSV
($18$ queries), \methJEVDB ($13$), or \methScaleDoc ($1$).
Where \methCSV is fastest, its clusters answer almost every document, and \methMiqro sends no
band to the oracle on any of these $18$ queries. On $13$ of
them, it stops at checkpoint 1 and takes only $0.3$ to $4$\,s longer than
\methCSV, for the top-up labels. On the other $5$, it also computes the Jev
scores and takes $3$ to $35$\,s longer (at most $1.5\times$ the time of
\methCSV). Where \methJEVDB is
fastest, \methMiqro takes at most $2.5$ times as long, because its
calibration leaves a wider band than that of \methJEVDB.

\begin{figure}[t]
\centering
\includegraphics[width=\linewidth]{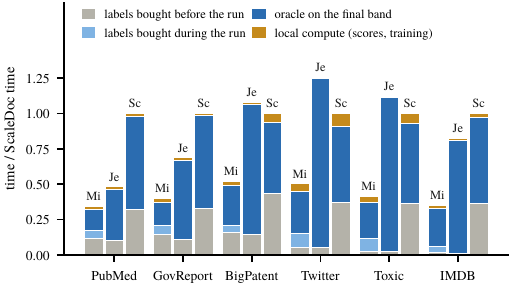}
\vspace*{-0.6cm}
\caption{End-to-end time split into the oracle time for labels
bought before the run, for labels bought during the run, and for the
final band, and the local compute (scores and training), relative to
\methScaleDoc's time on each corpus (Mi: \methMiqro, Je: \methJEVDB,
Sc: \methScaleDoc).}\label{fig:breakdown}
\vspace*{-0.4cm}
\end{figure}

\emph{Where the time goes.}
Figure~\ref{fig:breakdown} splits the end-to-end time of \methMiqro,
\methJEVDB, and \methScaleDoc. Oracle calls make up $89\%$ to $94\%$ of
\methMiqro's time; the scores and training make
up the rest. \methMiqro saves on two fronts. Against \methScaleDoc, it
buys far fewer labels before and during the run, fewer on $118$ of the $120$ queries. Against \methJEVDB,
it sends a smaller band to the oracle, because the per-query proxy
leaves fewer documents in its band than the Jev proxy alone.
\methMiqro buys more labels than \methJEVDB on every query, $95$K
more over the $120$ queries, but sends $839$K fewer documents of the
band to the oracle, about $9$ for each extra label. It makes fewer
oracle calls than \methJEVDB on $105$ of the $120$ queries.
The number of labels \methMiqro buys differs from query to
query, while \methScaleDoc and \methJEVDB buy a fixed number. On $47$ of the $120$ queries, \methMiqro buys none beyond
the shared sample and its top-up; on the others it buys up to $6{,}991$.

\emph{Additional comparison with ACTIS.}
ACTIS~\cite{actis2026} (\S\ref{sec:related}) is not one of the four
baselines, because it bounds precision and recall instead of accuracy. We
run its public code on the Jev scores and convert $\alpha$ into one target
for precision and recall that implies accuracy $\alpha$. ACTIS then meets the accuracy target on all $120$
queries. \methMiqro is $1.6$ (\dsIMDB) to $2.3\times$ (\dsPubMed) faster
than ACTIS in mean time, and faster on $116$ of the $120$ queries. This
includes \dsToxic and \dsIMDB, where ACTIS is faster than all four
baselines and \methMiqro is $1.8$ and $1.6\times$ faster than ACTIS. The
converted target can be stricter than necessary. We therefore also run
ACTIS with $11$ precision and recall targets from $0.50$ to $0.99$ and
take, for each query, the fastest run whose accuracy is at least $\alpha$.
A user could not choose this run, because its accuracy is known only after
the oracle has labeled every document. Even then, \methMiqro is $1.2$ to
$1.8\times$ faster than ACTIS.

\subsection{Accuracy}\label{sec:exp:acc}

\methMiqro meets the target on $118$ of the $120$ queries; the two
misses are one query on \dsGovReport (accuracy $0.893$) and one on \dsBigPatent ($0.898$), thus missing by a hair.
The baselines meet the target on $117$ to $120$ of the $120$ queries
(Table~\ref{tab:e2e}). \methBARGAIN, which comes with a statistical
guarantee, meets it on $117$; three of its \dsBigPatent queries fall
below the target. \methMiqro gives no formal guarantee, but in our runs it meets
the target about as often as the baselines.

To test how often the accuracy target is missed when the shared sample is drawn
again, we reran each \dsPubMed query with $10$ different shared samples
($200$ runs). Accuracy fell below $0.9$ in $6$ of the $200$ runs
($3\%$). The mean end-to-end time over the $200$ runs is $177.2$\,s,
$1.36\times$ faster than the best baseline.

\subsection{Changing the Accuracy Target, the Oracle, and the Settings}\label{sec:exp:robust}

\begin{figure}[t]
\centering
\includegraphics[width=\linewidth]{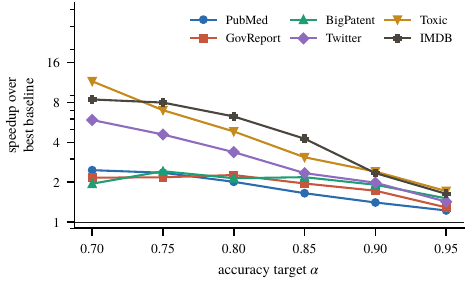}
\vspace*{-0.6cm}
\caption{Speedup of \methMiqro over the best of the four baselines
as the accuracy target changes.}\label{fig:alpha}
\vspace*{-0.2cm}
\end{figure}

\emph{Accuracy target.}
Figure~\ref{fig:alpha} shows the speedup of \methMiqro over the best
baseline for targets from $0.70$ to $0.95$. \methMiqro is faster than the best baseline at every target
on every corpus, by $1.2$ to $1.7\times$ at $\alpha=0.95$ and by $1.9$
to $11.6\times$ at $\alpha=0.70$. The speedup is largest at the low
targets of \dsTwitter, \dsToxic, and \dsIMDB, $4.6$ to $11.6\times$ at
$\alpha\le 0.75$, where
\methMiqro stops at checkpoint 1 or 2 on most queries. Over all targets and
corpora, \methMiqro meets the target on $711$ of the $720$ queries, and
misses it on at most $2$ of the $20$ queries of a corpus.

\begin{table}[t]
\centering\small
\caption{Two other oracles at $\alpha=0.9$. \methMiqro's mean
end-to-end time (s), its speedup over the best baseline, the number of
queries on which it is faster than the fastest baseline, and the number
that meet the accuracy target (of $20$).}\label{tab:oracles}
\vspace*{-0.3cm}
\footnotesize\setlength{\tabcolsep}{3pt}
\begin{tabular}{@{}l rrrr rrrr@{}}
\toprule
& \multicolumn{4}{c}{Gemma 31B} & \multicolumn{4}{c}{Llama 405B} \\
\cmidrule(lr){2-5}\cmidrule(lr){6-9}
Corpus & time & $\times$ & faster & met & time & $\times$ & faster & met \\
\midrule
\dsPubMed    & 94.1 & 1.62 & 15 & 20 & 293.3 & 1.45 & 11 & 19 \\
\dsGovReport & 127.1 & 2.08 & 17 & 20 & 534.7 & 1.86 & 16 & 20 \\
\dsBigPatent & 28.5 & 1.33 & 9 & 20 & 159.1 & 1.97 & 17 & 20 \\
\dsTwitter   & 54.6 & 2.18 & 17 & 20 & 272.6 & 2.12 & 16 & 20 \\
\dsToxic     & 104.8 & 2.44 & 15 & 20 & 563.9 & 2.70 & 16 & 18 \\
\dsIMDB      & 378.8 & 2.61 & 15 & 20 & \multicolumn{4}{c}{oracle too expensive ($\approx$\$3.4K)} \\
\bottomrule
\end{tabular}
\vspace*{-0.2cm}
\end{table}

\emph{Oracle.}
Table~\ref{tab:oracles} repeats the comparison with \gemmaLLM and
\bigLLM as the oracle. We do not run \bigLLM on \dsIMDB, where the labels would take about $126$ hours on eight A100 GPUs, about \$$3{,}400$ at cloud on-demand prices.
\methMiqro is $1.3$ to $2.6\times$ faster than the best baseline with
\gemmaLLM and $1.5$ to $2.7\times$ with \bigLLM, and faster than the
fastest baseline on $9$ to $17$ of the $20$ queries of each corpus with
\gemmaLLM and on $11$ to $17$ with \bigLLM. The lowest count, $9$, is on
\dsBigPatent with \gemmaLLM, where \methCSV is fastest on $10$ queries, by
at most $1.7$\,s. \methMiqro meets the accuracy target
on every query except one \dsPubMed query and two \dsToxic queries with \bigLLM. With GPT-4o-mini
on \dsPubMed, \methMiqro is
$1.6\times$ faster than the best baseline, faster than the fastest
baseline on $14$ of the $20$ queries, and meets the target on $19$.

\emph{Settings.}
\methMiqro has three settings of its own, with the same values on every
corpus: the confidence parameter $\delta$ of the error rates ($0.05$), the
split of the first labels between training and calibration ($1{:}2$), and
the cap on purchases ($8$). We change one at a time on \dsPubMed and
\dsTwitter. $\delta$ matters most, and it trades time for accuracy. With
$\delta=0.01$, the error charges grow and \methMiqro is $14\%$ to $16\%$
slower; with $\delta=0.10$, it is at most $3\%$ faster but one \dsPubMed
query misses the target. A split of $1{:}1$ or $1{:}3$ changes the time by
at most $6\%$, and a cap of $4$ or $16$ by at most $2\%$. In every setting,
\methMiqro stays $1.21$ to $1.99\times$ faster than the best baseline.

\subsection{Where the Savings Come From}\label{sec:exp:ablation}

Table~\ref{tab:ablation} removes one part of \methMiqro at a time and
reports the mean end-to-end time relative to \methMiqro.

\begin{table}[t]
\centering\small
\caption{Mean end-to-end time of each variant divided by that of
\methMiqro (higher is slower), with misses of the accuracy target (of
$20$ queries) in parentheses. \methMiqro misses one query on \dsGovReport
and one on \dsBigPatent. Violating Rule~1: time relative to the same runs
without the violation, and misses without $\to$ with the violation, of
$60$ runs per corpus ($20$ queries, three runs each).}\label{tab:ablation}
\vspace*{-0.3cm}
\footnotesize\setlength{\tabcolsep}{2.5pt}
\begin{tabular}{@{}lrrrr@{}}
\toprule
Variant & \dsPubMed & \dsGovReport & \dsBigPatent & \dsTwitter \\
\midrule
Separate samples per proxy & 1.25 & 1.25 & 1.17 & 1.17 (1) \\
No Jev input & 1.17 & 1.11 (1) & 1.10 & 1.25 (1) \\
Fixed label budget & 1.10 & 1.14 (1) & 1.08 & 1.32 \\
Choose once & 1.05 & 1.02 (1) & 1.05 (1) & 1.25 \\
Answer clusters at the start & 1.06 & 1.03 & 1.04 & 1.06 \\
No cluster proxy & 1.01 & 0.96 (1) & 0.96 (1) & 1.05 \\
\midrule
No Jev proxy & 1.03 & 1.03 & 1.04 (1) & 1.01 \\
No per-query proxy & 1.15 & 1.05 (1) & 1.10 & 1.36 \\
No Jev score at all & 2.37 (1) & 2.23 & 1.26 & 1.53 (1) \\
\midrule
Violating Rule~1 & \multicolumn{2}{c}{\dsPubMed} & \multicolumn{2}{c}{\dsTwitter} \\
\quad condition (M) & \multicolumn{2}{c}{1.00 (1$\to$2)} & \multicolumn{2}{c}{0.97 (0$\to$3)} \\
\quad condition (U) & \multicolumn{2}{c}{1.00 (1$\to$1)} & \multicolumn{2}{c}{1.02 (0$\to$0)} \\
\quad condition (I) & \multicolumn{2}{c}{0.97 (2$\to$7)} & \multicolumn{2}{c}{0.89 (0$\to$6)} \\
\bottomrule
\end{tabular}
\vspace*{-0.2cm}
\end{table}

\emph{Sharing labels.}
In the first row, the three proxies
each buy their own uniform sample, as the existing methods do; all
other steps are unchanged. This makes \methMiqro $17\%$ to
$25\%$ slower.

\emph{Deciding by cost.}
With a fixed label budget, \methMiqro buys the labels of the per-query
proxy in one purchase of the size \methScaleDoc uses, and is $8\%$ to
$32\%$ slower. Choosing once from the shared sample, as Stretto does for
semantic operators~\cite{sanmartino2026stretto}, is $2\%$ to $25\%$
slower. The first buys labels that the query does not need, and the second
leaves a wider band for the oracle.

\emph{Purchase rules of ACTIS and OASIS.}
We also replace Rule~2 after the initial training by the rules with which ACTIS
buys calibration labels and OASIS buys training labels
(\S\ref{sec:related}), adapted to our bands. On the six corpora, the OASIS
rule is up to $24\%$ slower. The ACTIS rule is $1\%$ to $10\%$ slower on
four corpora, but $2\%$ faster on \dsBigPatent and $6\%$ on \dsIMDB. The ACTIS
rule keeps buying batches of $100$ calibration labels, up to $3{,}900$ per
query on \dsIMDB, while Rule~2 considers one purchase of $|\Tset|$ labels at
a time and on some queries stops although many
purchases together would pay off (\S\ref{sec:plans:cost}). However, the ACTIS rule and the OASIS rule each miss the accuracy target
on $7$ of the $120$ queries, against only $2$
with Rule~2. Rule~2 thus misses the target least often and
is as fast as or faster than the ACTIS and the OASIS rule on four of the six corpora. Rule~2
compares training and calibration purchases by end-to-end time, while the ACTIS rule and the OASIS rule, as used here, each buy only one kind of label.

\emph{Deciding late which clusters to answer.}
Answering the candidate clusters right after the vote, as \methCSV
does, makes \methMiqro $3\%$ to $6\%$ slower on the four corpora of
Table~\ref{tab:ablation}, $9\%$ on \dsToxic, and $8\%$ on \dsIMDB. The
loss comes from the queries where only some clusters agree. There, the
wrong answers of the clusters spend error budget that the per-query
proxy would have spent on a smaller band; on \dsPubMed query 11,
deciding late cuts the time from $154$\,s to $71$\,s. Leaving out the
cluster proxy altogether changes the time by $-4\%$ to $+5\%$ on the six
corpora. Without it,
$3$ of the $40$ queries of \dsToxic and \dsIMDB miss the accuracy
target, against none with it.

\emph{Sharing scores.}
Without the Jev score as an input of the per-query proxy, \methMiqro is
$10\%$ to $25\%$ slower. The middle rows separate this role of the Jev score
from its role as the score of a proxy that can end the query. Without the
Jev proxy, \methMiqro is $1\%$ to $4\%$ slower,
without the per-query proxy $5\%$ to $36\%$, and without the Jev score at all
$26\%$ to $137\%$. Losing one role of the Jev score thus costs at most
$25\%$, and losing both costs more on every corpus. The Jev score alone does not
explain the speed of \methMiqro, however. \methJEVDB uses the same scores and is
$1.4$ to $2.5\times$ slower than \methMiqro on these four corpora
(Table~\ref{tab:e2e}), and \methMiqro without any Jev score is still $1.1$ to
$1.5\times$ faster than the fastest of the three baselines that use no Jev
score.

\emph{Violating Rule~1.}
In the last rows, labels that violate one condition also calibrate:
labels outside $\Gset$ for (M), top-up labels and labels bought inside
the band for (U), and training labels of the per-query proxy that come
from the shared sample for (I). Calibrating on training labels needs the
scores of the proxy on its own training documents. Both runs for (I)
therefore use a variant of the per-query proxy that
computes these scores.
Over the $120$ runs of the two corpora, violating (I) raises the misses
of the accuracy target from $2$ (with this variant) to $13$, and violating (M) from $1$ to
$5$. The proxy is wrong less
often on these labels than on $\Rset$, and the error charge becomes too
low; the plan is up to $11\%$ faster but less accurate.
Violating (U) does not change the number of misses. Its labels are few
(top-up) or come from the band, where documents are hard to classify, so no proxy
looks more accurate on them than on $\Rset$.

\subsection{Checking the Run-Time Decisions}\label{sec:exp:decisions}

\emph{Which proxy is kept at the stop.}
\methMiqro stops at checkpoint 1 on $2$, $0$, $6$, $3$, $3$, and $3$ of
the $20$ queries of \dsPubMed, \dsGovReport, \dsBigPatent, \dsTwitter,
\dsToxic, and \dsIMDB. All $17$ of these queries meet the accuracy
target. \methMiqro keeps the Jev proxy for $10$, $9$, $9$, $3$,
$3$, and $9$ queries, and the per-query proxy for the others. The
cluster proxy answers at least one cluster on $5$, $6$, $10$, $4$, $4$,
and $4$ of the $20$ queries.

\emph{Stopping.}
To check the decision to stop, we forced the plan to continue past the point
where \methMiqro stopped, on every query of \dsPubMed and \dsTwitter.
Continuing did not lower the end-to-end time on $19$ of
the $20$ queries of \dsPubMed and on $15$ of \dsTwitter. On the other
queries, continuing would have saved $0.2\%$ and $2.9\%$ of the total time on
the corpus, and at most $47$\,s for one query.
From checkpoint 3 on, Rule~2 uses a simplified cost of stopping, computed
with no cluster answered (\S\ref{sec:miqro:jev}). With the exact cost, which also
answers the best feasible set of clusters (\S\ref{sec:miqro:finish}), every
decision at the $323$ checkpoints $h\ge3$ of the $120$ queries would be the same. The
simplified cost is therefore a safe substitute for the exact one.

\emph{Predictions.}
On the six corpora, the band predicted for a calibration purchase
differs from the measured band by a median of $8\%$ to $22\%$ per corpus
($107$ purchases). From the second training purchase on (the first is
predicted with band $0$, \S\ref{sec:miqro:proxy}), the
median difference is $7\%$ to $18\%$
per corpus ($67$ purchases).

\vspace*{-0.2cm}
\subsection{Where Miqro Does Not Help}\label{sec:exp:limits}

\emph{One step ahead.}
Rule~2 predicts only the next step (\S\ref{sec:plans:cost}), so it misses a gain
that needs several purchases. Two results show the size of this loss. The ACTIS
rule, which keeps buying calibration labels, is $2\%$ faster than Rule~2 on
\dsBigPatent and $6\%$ on \dsIMDB (\S\ref{sec:exp:ablation}). Continuing past the
stop would have saved $0.2\%$ and $2.9\%$ of the total time on \dsPubMed and
\dsTwitter (\S\ref{sec:exp:decisions}).

\emph{Queries that one proxy suits.}
A fixed plan is faster than \methMiqro when its one proxy happens to suit the
query. This is the case on $32$ of the $120$ queries, where the fastest
baseline is \methCSV ($18$ queries), \methJEVDB ($13$), or \methScaleDoc ($1$)
(\S\ref{sec:exp:e2e}). On these queries, \methMiqro takes at most $35$\,s longer
than \methCSV and at most $2.5$ times as long as \methJEVDB.

\vspace*{-0.1cm}
\section{Related Work}\label{sec:related}

\emph{Semantic filters with a fixed kind of proxy.}
\methLOTUS~\cite{patel2024lotus} and \methBARGAIN~\cite{bargain2025}
threshold the score of a small LLM; \methBARGAIN chooses its sample
adaptively to give a statistical guarantee.
\methJEVDB~\cite{wang2026jevdb} thresholds the score of a pre-built
relevance model, and \methCSV~\cite{csv2026} votes in clusters of
embeddings. \methScaleDoc~\cite{scaledoc} and
Falcon~\cite{falcon2026} train a per-query proxy on a fixed number of
oracle labels. Task Cascades~\cite{shankar2026taskcascades} and
CascadeFilter~\cite{cascadefilter2026} chain several cheaper stages
before the oracle and set the thresholds of the stages on a labeled
sample. Chung et al.~\cite{chung2026proxy} answer all documents with
either a per-query proxy or the LLM, depending on the accuracy of the
proxy on its training sample. Each of these methods fixes its kind of
proxy, or its chain of stages, before the run. None of them switches to
another kind of proxy during the run or passes the labels of one kind of
proxy to another. \methMiqro does both, and lets different proxies
answer different parts of the corpus (clusters and score ranges).

\emph{Adaptive label purchase.}
ACTIS~\cite{actis2026} calibrates one pre-built proxy and stops
buying calibration labels when the predicted saving in oracle calls no
longer exceeds the cost of the next batch. OASIS~\cite{zou2026oasis}
trains one per-query proxy until its scores stop changing, and then
calibrates it on a separate sample until the thresholds stop changing.
Each of the two methods has one proxy. Neither states when a label bought
for one proxy may calibrate another (Rule~1) or compares the cost of
training labels, calibration labels, and a further proxy (Rule~2).
SpareLLM~\cite{jo2025sparellm} looks for a cheaper LLM that can replace an expensive one for a whole task, and stops
profiling the candidates when the expected cost of more profiling exceeds
its expected gain. Active learning~\cite{settles2009active} chooses which
labels train one model best under a label budget; the training purchases
of \methMiqro, drawn inside the band, are a form of its uncertainty
sampling.

\emph{Optimizing programs of semantic operators.}
Palimpzest~\cite{liu2024palimpzest}, \methLOTUS, and
DocETL~\cite{shankar2024docetl} provide semantic operators and
optimize plans of several operators.
The implementation of each operator is chosen by
Stretto~\cite{sanmartino2026stretto}, Abacus~\cite{russo2026abacus}, and
CADENZA~\cite{ha2027cadenza}.
Stretto runs every candidate implementation on one sample of $100$ tuples
and picks the plan before execution, and CADENZA tunes on a validation
set how tuples are routed to implementations. \methMiqro works one level
below. It is an implementation of a single filter that such a system
could select, and it makes its choices during the run.

\emph{Model cascades and distillation.}
A model cascade sends every input to a cheap model first and only
the inputs on which this model is not confident to an expensive
model~\cite{viola2001rapid,bolukbasi2017adaptive,chen2023frugalgpt}.
ThriftLLM~\cite{huang2025thriftllm} instead selects an ensemble of LLMs
for a classification task. In databases, cheap proxies skip expensive
model calls in video analytics
(NoScope~\cite{kang2017noscope}, BlazeIt~\cite{kang2019blazeit}) and in
approximate selection with guarantees (SUPG~\cite{kang2020supg}).
Training a small model to reproduce the answers of a large model is
called distillation~\cite{hinton2015distilling}. The per-query proxy of
\methMiqro is a small model of this kind, trained during the query on the
oracle's labels for one predicate.

\emph{Re-optimization and reuse of intermediate results.}
Relational systems re-optimize a plan during the
query~\cite{kabra1998midquery,avnur2000eddies,markl2004pop}, and the new
plan can reuse the intermediate results already
materialized~\cite{kabra1998midquery,markl2004pop}. \methMiqro
applies this idea to oracle labels and scores, where reuse needs the
conditions of Rule~1 because a label can bias the error estimate of
another proxy. SemViews~\cite{semviews2026} reuses labels across
queries, as inputs of a per-query proxy for a new predicate. Rule~1
reuses labels across the proxies of one query, and the two can be combined.

\vspace*{-0.2cm}
\section{Conclusion}\label{sec:conclusion}

Each of the four baselines fixes one kind of proxy before the run and
labels its own sample for that proxy. Following the principle \emph{buy once, decide many}, \methMiqro combines a cluster, a
pre-built, and a per-query proxy in one plan under two rules. A label or
a score obtained for one proxy is reused by every later proxy under the
conditions of Rule~1, and Rule~2 takes a step only if its predicted
cost is below the known cost of stopping. On six corpora, \methMiqro is
$1.4$--$2.4\times$ faster than the best baseline of each
corpus and meets the accuracy target on $118$ of $120$ queries
(baselines: $117$ to $120$).

\emph{Limits and future work.}
(1) The order in which \methMiqro runs its proxies is fixed. Choosing the
next proxy at a checkpoint needs a prediction $\hat m_{h+1}(x)$ for a
proxy that has not run yet. (2) Where no relevance model like Jev exists,
a small LLM could take its place at a higher cost per document. (3) A bound
that accounts for thresholds and clusters chosen on the same labels would
add a formal guarantee. (4) Sharing labels across the filters and other
semantic operators of one query is left open.

\bibliographystyle{ACM-Reference-Format}
\bibliography{references,vldb_extra}

\end{document}